\documentclass[12pt]{article}

\usepackage[utf8]{inputenc}
\usepackage[T1]{fontenc}
\usepackage{mathpazo}
\usepackage{amsmath,amssymb,amsthm}
\usepackage{enumerate}
\usepackage[round,authoryear]{natbib}
\usepackage{geometry}
\usepackage{microtype}
\usepackage{hyperref}
\usepackage{orcidlink}
\usepackage{authblk}

\hypersetup{colorlinks=true,citecolor=blue,linkcolor=blue,urlcolor=blue}

\newtheorem{theorem}{Theorem}
\newtheorem{proposition}{Proposition}

\newtheorem{example}{Example}
\newtheorem{remark}{Remark}
\renewenvironment{proof}[1][Proof]{\noindent\emph{#1.} }{\hfill$\square$\vspace{5pt}}

\newcommand{\QW}{\mathcal{Q}^{W}}
\newcommand{\M}{\mathcal{M}}
\newcommand{\St}{\mathcal{S}}

\begin{document}

\title{The lattice of worker-quasi-stable matchings under strong substitutability for firms\thanks{We thank Bettina Klaus and participants in the Seminar in Microeconomics at HEC Lausanne and the XXV JOLATE at Universidad Nacional de San Luis for helpful comments and suggestions.
E-mails: \href{mailto:agustinbonifacio@gmail.com}{\texttt{agustinbonifacio@gmail.com}} (A. G. Bonifacio),
\href{mailto:noemjuarez@gmail.com}{\texttt{noemjuarez@gmail.com}} (N. Juarez),
\href{mailto:pbmanasero@email.unsl.edu.ar}{\texttt{pbmanasero@email.unsl.edu.ar}} (P. B. Manasero).}}

\author[1,2]{Agustín G. Bonifacio \orcidlink{0000-0003-2239-8673}}
\author[1]{Noelia Juarez \orcidlink{0000-0002-1610-2031}}
\author[1]{Paola B. Manasero \orcidlink{0000-0003-0384-499X}}
\affil[1]{Instituto de Matem\'{a}tica Aplicada San Luis,
Universidad Nacional de San Luis and CONICET, San Luis, Argentina.}
\affil[2]{GATE Lyon--St-Étienne, Université Jean Monnet, Saint-\'Etienne, France.}

\date{}
\maketitle

\begin{abstract}
We study worker-quasi-stable matchings in many-to-many markets. Under substitutability, this set is known to be a lattice for Blair's order. We show that if firms' preferences are strongly substitutable, while workers' preferences remain substitutable, it is also a lattice for the firms' unanimous order. Its join has a particularly simple form: each firm receives its preferred assignment among the two matchings. We also show that a known Tarski operator for worker-quasi-stable matchings is isotone for the unanimous order and has the stable matchings as its fixed points.


\end{abstract}

\section{Introduction}

The lattice structure of stable matchings is a basic tool in matching theory. With multiple partners and substitutable preferences, \citet{blair1988lattice} obtains this structure through a revealed-preference order: one matching dominates another for firms when every firm chooses its assignment in the former from the union of its assignments in the two matchings. The firms’ unanimous order compares each firm’s assignments in two matchings directly according to its primitive preferences. It is precisely the Pareto order for firms: one matching weakly dominates another if every firm weakly prefers its assignment in the former to its assignment in the latter.

Blair dominance implies unanimous dominance, but the converse need not hold. Consequently, Blair's order can leave two matchings incomparable even when every firm weakly prefers the same one. Establishing a lattice under the unanimous order therefore allows the lattice structure to reflect these additional welfare comparisons. Such a conclusion does not follow automatically from a lattice result under Blair's order, since admitting additional comparisons changes the sets of upper and lower bounds. Indeed, as \citet{echenique2006theory} emphasize, substitutability alone does not generally yield a lattice of stable matchings under the unanimous order.

Positive unanimous-order results are known on stronger domains. For example, \citet{martinez2001lattice} study stable many-to-one matchings under substitutability and $q$-separability,  while \citet{wu2018lattice} obtain 
a lattice of envy-free matchings under the workers’ unanimous order.\footnote{In their many-to-one model, envy-freeness is stronger than
firm-quasi-stability. It rules out justified envy even when a firm has a
vacancy: a worker who prefers that firm to her current assignment cannot
outrank one of its employees in the firm's ranking. Quasi-stability notions 
generalize the one-to-one simple matchings introduced by
\citet{sotomayor1996non}. For related work in many-to-one markets, see
\citet{cantala2004restabilizing,cantala2011agreement}.} Envy-freeness implies firm-quasi-stability, which permits blocking pairs provided each firm retains all its current workers when choosing from the workers willing to join it. Worker-quasi-stability reverses the roles of firms and workers and requires each worker to retain all her current firms when choosing from the firms willing to employ her. 
\citet{bonifacio2022lattice} show in a many-to-one market that worker-quasi-stable matchings form a lattice under Blair's order and support a Tarski re-equilibration operator. \citet{bonifacio2026lattice} extend these results to many-to-many markets. This raises a simple question: under what preference restriction does the worker-quasi-stable set form a lattice under the firms' unanimous order?

We provide a one-sided answer. Workers need only have substitutable preferences, while firms are required to have strongly substitutable preferences in the sense of \citet{echenique2006theory}. The worker-quasi-stable set is then closed under the pointwise operation that gives each firm its preferred assignment from two matchings, and this operation is its join under the unanimous order. Finiteness and the presence of the empty matching complete the lattice result. Strong substitutability is a familiar, economically meaningful strengthening of substitutability that has also been used to study stronger notions of stability and median stable outcomes; see \citet{klauswalzl2009contracts} and \citet{chenetal2016median}.

As a secondary result, we show that the Tarski operator of \citet{bonifacio2026lattice} is isotone for the unanimous order. Its fixed points are precisely the stable matchings. Thus, the stable set is itself a lattice under the firms' unanimous order even though strong substitutability is imposed only on firms. This complements the bilateral standard-order result of \citet{echenique2006theory}.

\section{The unanimous-order lattice}

Let $F$ and $W$ be finite disjoint sets of firms and workers, respectively. For each $i \in F \cup W$, let $A_i$ be the set of agents on the other side of the market. Each $i\in F\cup W$ has a strict preference relation $P_i$ over $2^{A_i}$, with associated weak relation $R_i$ and choice function $C_i$ such that, for each $S\in 2^{A_i}$, 
\[
C_i(S)=\max_{P_i}\{S' \in 2^{A_i}: S'\subseteq S\}.
\]  
Preferences are \emph{substitutable} if $x\in S'\subseteq S$ and $x\in C_i(S)$ imply $x\in C_i(S')$ for each pair $S,S' \in 2^{A_i}$. Since choice functions induced by strict preferences are \emph{consistent},\footnote{Consistency means that $C_i(S')=C_i(S)$ whenever $C_i(S)\subseteq S'\subseteq S\subseteq A_i$.} substitutable preferences induce \emph{path-independent} choice functions \citep{aizerman1981general}, i.e.,
\[
C_i(S\cup S')=C_i\bigl(C_i(S)\cup S'\bigr)
\]
for each pair $S,S' \in 2^{A_i}$. A firm's preferences are \emph{strongly substitutable} if, for each
$w\in W$ and each pair
$S,S'\subseteq W$ with $S=C_f(S)$, $S'=C_f(S')$, and $S'\,P_f\,S$, 
\[
w\in C_f(S'\cup\{w\})\quad\text{ implies }\quad w\in C_f(S\cup\{w\}).\footnote{This version is formulated on sets that the firm chooses from
themselves; see \citet[Remark~6.7]{echenique2006theory}.}
\] 
Strong substitutability means that a worker's hiring appeal does not diminish as
the firm's workforce becomes less preferred: if a firm would hire $w$ when its
chosen team is $S'$, it will also hire $w$ when its chosen team is any less
preferred self-chosen workforce $S$. Strong substitutability implies substitutability 
\citep{echenique2006theory}.

A \emph{matching} is a map $\mu:F\cup W\longrightarrow 2^{F\cup W}$ such that, for each $f \in F$ and $w \in W$, (i) $\mu(f)\subseteq W$, (ii) $\mu(w)\subseteq F$, and (iii) $w\in\mu(f)$ if and only if $f\in\mu(w)$. It is \emph{individually rational} if $C_i(\mu(i))=\mu(i)$ for each $i \in F \cup W$. Let $\M$ denote the set of all matchings. For $\mu\in\M$ and $w\in W$, define
\[
F_w^\mu=\{f\in F:w\in C_f(\mu(f)\cup\{w\})\}.
\]
Thus, $F_w^\mu$ is the set of firms that would choose worker $w$ if $w$ were added to their current workforce, possibly dropping some current workers.

\begin{remark}\label{rem}
    \em If $\mu$ is individually rational for firms, then $\mu(w) \subseteq F_w^\mu$ for each $w \in W$. This observation is Lemma~1(i) in \citet{bonifacio2026lattice}. \hfill $\triangle$
\end{remark}

A matching $\mu$ is \emph{worker-quasi-stable} if it is individually rational and
\[
\mu(w)\subseteq C_w(\mu(w)\cup T)
\quad\text{for each }w\in W\text{ and each }T\subseteq F_w^\mu.
\]
This condition requires each worker to retain all current firms in the worker's chosen bundle when considering any collection of firms willing to hire that worker. Additional mutually acceptable relationships are allowed, but these opportunities must not lead the worker to discard an existing relationship. Let $\QW$ denote the set of all worker-quasi-stable matchings.\footnote{Note that $\QW\neq\emptyset$ since the empty matching $\mu_{\emptyset}$, in which all
agents are unassigned, belongs to $\QW$.}

The \emph{unanimous order for firms}, denoted $\geq_F$, is defined as follows. For $\mu,\mu'\in\M$, 
\[
\mu\geq_F\mu'\quad\text{ if and only if }\quad
\mu(f)\,R_f\,\mu'(f)\text{ for each }f\in F.
\]

Given $\mu,\mu'\in\M$, define matching  $\sigma_{\mu,\mu'}$ by assigning to each firm its preferred assignment from the two matchings: $$\sigma_{\mu,\mu'}(f)=\max_{P_f}\{\mu(f),\mu'(f)\} \text{ for each } f \in F,$$ and $$\sigma_{\mu,\mu'}(w)=\{f \in F :w\in\sigma_{\mu,\mu'}(f)\} \text{ for each } w \in W.$$

Our main result is presented next.

\begin{theorem}\label{thm:lattice}
Suppose that workers' preferences are substitutable and firms' preferences are strongly substitutable. For each pair $\mu,\mu'\in\QW$,
\begin{enumerate}
    \item[(i)] $\sigma_{\mu,\mu'}\in\QW$, and
    \item[(ii)] $\mu\vee_F\mu'=\sigma_{\mu,\mu'}.$
\end{enumerate}
Consequently, $(\QW,\geq_F)$ is a lattice.
\end{theorem}

\begin{proof}
Let $\mu,\mu' \in \QW$ and consider matching $\sigma_{\mu,\mu'}.$ For short, write $\sigma=\sigma_{\mu,\mu'}$. 

(i) Individual rationality for firms follows because $\sigma(f)$ equals either $\mu(f)$ or $\mu'(f)$,  and both $\mu$ and $\mu'$ are already individually rational. Next, we show that $\sigma$ is individually rational for workers. Let $w \in W$. First, we show that
\begin{equation}\label{eq:intersection}
F_w^\sigma\subseteq F_w^\mu\cap F_w^{\mu'}.
\end{equation} 
If $f\in F_w^\sigma$ and, say, $\sigma(f)=\mu(f)\,R_f\,\mu'(f)$, then
$w\in C_f(\mu(f)\cup\{w\})$ and thus $f\in F_w^\mu$. If $\mu(f)=\mu'(f)$, then
trivially $f\in F_w^{\mu'}$. Otherwise $\mu(f)\,P_f\,\mu'(f)$, and both sets are
choice sets by individual rationality, so strong substitutability gives
$w\in C_f(\mu'(f)\cup\{w\})$, i.e., $f\in F_w^{\mu'}$. Thus
$f\in F_w^\mu\cap F_w^{\mu'}$ and \eqref{eq:intersection} holds.  
Since $F_w^\sigma\subseteq F_w^{\mu}$ by \eqref{eq:intersection}, substitutability implies that
\begin{equation}\label{interseccion2}
C_w(F_w^{\mu})\cap F_w^\sigma\subseteq C_w(F_w^\sigma).
\end{equation}
As $\mu$ is worker-quasi-stable, taking $T=F_w^\mu$ in the definition of worker-quasi-stability and using Remark \ref{rem} gives $\mu(w)\subseteq C_w(F_w^\mu)$. This, together with \eqref{interseccion2}, implies that
\begin{equation}\label{interseccion3}
\mu(w)\cap F_w^\sigma\subseteq C_w(F_w^\sigma).
\end{equation}
In an analogous way we obtain,
\begin{equation}\label{interseccion4}
\mu'(w)\cap F_w^\sigma\subseteq C_w(F_w^\sigma).
\end{equation}
By the definition of $\sigma$ and Remark \ref{rem}, $\sigma(w)\subseteq(\mu(w)\cup\mu'(w))\cap F_w^\sigma$. 
By \eqref{interseccion3} and \eqref{interseccion4},
$(\mu(w)\cup\mu'(w))\cap F_w^\sigma\subseteq C_w(F_w^\sigma)$.
Hence, 
\begin{equation}\label{sigma en choice de F}
    \sigma(w)\subseteq C_w(F_w^\sigma)
\end{equation}
and then, for each $f \in \sigma(w)$, substitutability  implies $f \in C_w(\sigma(w))$. Therefore, $C_w(\sigma(w))=\sigma(w)$ and $\sigma$ is individually rational for workers as well. 

Next, to see that $\sigma$ is worker-quasi-stable,  let $T\subseteq F_w^\sigma$. By Remark \ref{rem}, we have that $\sigma(w)\cup T\subseteq F_w^\sigma.$ By substitutability,
\[
C_w(F_w^\sigma)\cap (\sigma(w) \cup T) \subseteq C_w(\sigma(w)\cup T)
\] 
and, since  $\sigma(w)\subseteq C_w(F_w^\sigma)$ by \eqref{sigma en choice de F}, $\sigma(w)\subseteq C_w(\sigma(w)\cup T)$. Thus, $\sigma\in\QW$.

(ii) By (i), $\sigma\in\QW$. By definition, $\sigma\geq_F\mu$ and $\sigma\geq_F\mu'$ . If $\nu\in\QW$ is any other upper bound of $\mu$ and $\mu'$ then, for each $f \in F$, we have  $\nu(f)\,R_f\,\mu(f)$ and $\nu(f)\,R_f\,\mu'(f)$. Then, $$\nu(f)\,R_f\,\max_{P_f}\{\mu(f),\mu'(f)\}=\sigma(f)$$ and thus $\nu\geq_F\sigma$, so $\sigma$ is the join between $\mu$ and $\mu'.$

Finally, the empty matching $\mu_{\emptyset}$
is the minimum of $(\QW,\geq_F)$, since for each
$\mu\in\QW$ we have that $\mu(f)\,R_f\,\emptyset=\mu_{\emptyset}(f)$ for each $f \in F$ by individual rationality. A finite join-semilattice with a minimum
is a lattice: the meet of $\mu,\mu'$ is the join of their (nonempty, finite) set of
common lower bounds.
\end{proof}

The following example shows that without strong substitutability on the firms'
side, conclusions (i) and (ii) of Theorem \ref{thm:lattice} may fail: the pointwise maximum
need not belong to $\mathcal{Q}^W$, nor be the join.

\begin{example}\label{ex:failure}
Let $F=\{f_1,f_2\}$ and $W=\{w_1,w_2,w_3\}$. Omitting braces and commas, let
\[
\begin{array}{ll}
P_{f_1}: w_1w_3,\ w_2w_3,\ w_1,\ w_2,\ w_3,\emptyset,
&\quad P_{w_1}:f_2,\ f_1,\emptyset,
\\
P_{f_2}:w_2,\ w_1,\ w_3,\emptyset,&\quad P_{w_2}=P_{w_3}:f_1,\ f_2,\emptyset.
\end{array}
\] 
Unlisted sets are arbitrarily ordered below the empty set. These preferences are substitutable, but $P_{f_1}$ is not strongly substitutable: $w_2w_3P_{f_1}w_1$, yet $w_2$ is chosen from $w_2w_3$ and rejected from $w_1w_2$. The matchings
\[
\mu=(w_2w_3,w_1),\qquad \mu'=(w_1,w_2),
\]
where the coordinates list the assignments of $(f_1,f_2)$, belong to $\QW$. Their pointwise upper-bound candidate is $(w_2w_3,w_2)$, which assigns $w_2$ to both firms. Since $C_{w_2}(\{f_1,f_2\})=\{f_1\}$, this candidate is not individually rational and hence does not belong to $\QW$. Therefore, $\sigma_{\mu,\mu'}$ is not the join of $\mu$ and $\mu'$ in $(\mathcal{Q}^W,\geq_F)$.
 \hfill $\Diamond$
\end{example}

\section{A Tarski operator for the unanimous order}

Recall that a matching $\mu$ is \emph{blocked by a firm-worker pair $(f,w)$} if (i) $f \notin \mu(w)$, (ii) $w \in C_f(\mu(f)\cup \{w\})$, and (iii) $f \in C_w(\mu(w)\cup \{f\})$; whereas a  matching $\mu$ is \emph{(pairwise) stable} if it is individually rational and it is not blocked by any firm-worker pair.
Let $\St$ denote the set of all stable matchings. 

 \emph{Blair's order for firms}, denoted $\geq_F^B$, is defined as follows. For $\mu,\mu'\in \QW$, 
\[
\mu\geq_F^B\mu'\quad\text{ if and only if }\quad
C_f(\mu(f) \cup \mu'(f))=\mu(f)\text{ for each }f\in F.
\]

\begin{remark}\label{rem Blair}
    Let $\mu, \mu' \in \QW.$ Note that if $\mu \geq_F^B \mu'$, then $\mu \geq_F \mu'$. \hfill $\triangle$
\end{remark}

For $\mu\in\QW$ and $f \in F$, define
\[
B_f^\mu=\mu(f)\cup\{w\in W:f\in C_w(F_w^\mu)\}.
\]
The set $B_f^\mu$ contains firm $f$'s current workers together with those workers who choose $f$ from their full set of willing firms. It therefore represents the pool of current workers and potential applicants from which $f$ makes its next choice.

Define the operator $\mathcal{T}^F:\QW \longrightarrow \QW$ by
\begin{itemize}
    \item[(i)] for each $f \in F$, $\mathcal{T}^F[\mu](f)=C_f(B_f^\mu)$, and
    \item[(ii)] for each $w \in W$, $\mathcal{T}^F[\mu](w)=\{f:w\in \mathcal{T}^F[\mu](f)\}.$
\end{itemize}
The operator describes one simultaneous round of re-equilibration. Each worker selects a preferred bundle from the firms willing to hire that worker, and each firm then chooses its preferred workforce from its current workers and the resulting applicants. Workers' updated assignments are determined by these firms' choices. The operator leaves a matching unchanged precisely when that matching is stable.

Under substitutability, Theorem 2 in \cite{bonifacio2026lattice} shows that (i) $\mathcal{T}^F$ is well-defined and $\mathcal{T}^F[\mu]$ Blair-dominates $\mu$, (ii) $\mathcal{T}^F$ is isotone with respect to Blair's order, and (iii) the fixed points of $\mathcal{T}^F$ are precisely $\St$ . Strong substitutability for firms allows us to obtain the same results with respect to the unanimous order. 

\begin{proposition}\label{prop:tarski}
Suppose that workers' preferences are substitutable and firms' preferences are strongly substitutable. Then, 
\begin{enumerate}[(i)]
\item For each $\mu \in \mathcal{Q}^W$, $\mathcal{T}^F[\mu] \in \mathcal{Q}^W$ and $\mathcal{T}^F[\mu] \geq_F \mu$.
\item If $\mu, \mu' \in \mathcal{Q}^W$ and $\mu \geq_F \mu'$, then $\mathcal{T}^F[\mu] \geq_F \mathcal{T}^F[\mu']$. 
\item $\mathcal{T}^F[\mu]=\mu$ if and only if $\mu\in\St$. Consequently, $(\St,\geq_F)$ is a nonempty lattice.
\end{enumerate}

\end{proposition}

\begin{proof} (i) Follows from its counterpart of Theorem 2 in \cite{bonifacio2026lattice} and Remark \ref{rem Blair}. 

\noindent (ii) Let $\mu, \mu' \in \mathcal{Q}^W$ and $\mu \geq_F \mu'$.  Suppose, contrary to the claim, that for some $f \in F$, setting $X=\mathcal{T}^F[\mu](f)$ and $X'=\mathcal{T}^F[\mu'](f)$ we have
\[
X'\,P_f\,X.
\]
Because $X=C_f(B_f^\mu)$, it must be $X'\nsubseteq B_f^\mu$. Let $w\in X'\setminus B_f^\mu$. Since $w \in X'$ and $C_f(X')=X'$, $w \in C_f(X' \cup \{w\})$. 
Since $X=C_f(B_f^\mu)$ and $X'=C_f(B_f^{\mu'})$ are choice sets and
$X'\,P_f\,X$, strong substitutability implies $w\in C_f(X\cup\{w\})$. By path-independence,
$$C_f(X \cup \{w\})=C_f(C_f(B_f^\mu) \cup \{w\})=C_f(B_f^\mu \cup \{w\}),$$ so $w \in C_f(B_f^\mu \cup \{w\})$. As $\mu(f) \subseteq B_f^\mu$, substitutability gives $w \in C_f(\mu(f) \cup \{w\})$ i.e., $f \in F_w^\mu$. Next, we show that $F_w^\mu\subseteq F_w^{\mu'}$. Let $g \in F_w^\mu$, i.e.,
$w\in C_{g}(\mu(g)\cup\{w\})$. Since $\mu\geq_F\mu'$, $\mu(g)\,R_{g}\,\mu'(g)$. If
$\mu(g)=\mu'(g)$ we are done. Otherwise, as both are choice sets by individual rationality, $\mu(g)\,P_{g}\,\mu'(g)$ and  strong substitutability imply 
$w\in C_{g}(\mu'(g)\cup\{w\})$, i.e., $g\in F_w^{\mu'}$. Now, we claim that 
\begin{equation}\label{claim}
    f \notin C_w(F^{\mu'}_w).
\end{equation}
To see this, assume that $f \in C_w(F^{\mu'}_w)$. As $f \in F_w^\mu$ and $F_w^\mu\subseteq F_w^{\mu'}$, substitutability implies $f \in C_w(F_w^\mu)$, contradicting that $w \notin B_f^\mu$. So \eqref{claim} holds. On the other hand, $w\in X'\subseteq B_f^{\mu'}$ and \eqref{claim} imply $w\in\mu'(f)$. Worker-quasi-stability and $\mu'(w)\subseteq F_w^{\mu'}$ then give $f\in C_w(F_w^{\mu'})$, contradicting \eqref{claim}. Hence, (ii) holds.

\noindent (iii) That the fixed points of $\mathcal{T}^F$ are exactly $\St$ follows from Theorem 2 in \cite{bonifacio2026lattice} and Remark \ref{rem Blair}. By Theorem~\ref{thm:lattice}, $\QW$ is a finite lattice.  As (ii) makes $\mathcal{T}^F$ isotone, Tarski's fixed-point theorem \citep{tarski1955lattice} completes the proof.
\end{proof}

\section{Final remarks}


Theorem~\ref{thm:lattice} replaces Blair's revealed-preference comparison with the firms' primitive unanimous order at the cost of strengthening preferences only on the firm side. This result complements \citet[Theorem~9.7 and Corollary~9.9]{echenique2006theory},
who establish a lattice result for stable matchings when preferences are strongly substitutable on both sides.
Proposition~\ref{prop:tarski} (iii) shows that, for the firms' unanimous order,
ordinary substitutability on the worker side suffices when firms' preferences
are strongly substitutable. The proof uses the pointwise join on the larger set
of worker-quasi-stable matchings. On this lattice, the re-equilibration operator
is isotone and its fixed points are exactly the stable matchings, so Tarski's
theorem gives the stable set its lattice structure.

Finally, in matching markets with contracts
\citep{hatfield2005matching,hatfield2012matching}, two outcomes may assign a firm
the same workers on different terms. A natural question is whether
worker-quasi-stable outcomes also form a lattice in this setting when the
firms' unanimous order is defined over bundles of contracts.

\small
\bibliographystyle{ecta}
\bibliography{Unanimous_worker_quasi_stable}

\end{document}